\documentclass[11pt,letterpaper]{article}
\usepackage[margin=1in]{geometry}
\usepackage{amsmath,amssymb,amsthm,booktabs,array,mathtools}
\usepackage{xcolor}
\usepackage[colorlinks=true,linkcolor=black,citecolor=black,urlcolor=blue!50!black]{hyperref}
\hypersetup{pdftitle={Exact Rank of the One-Layer Boundary of Matrix Multiplication},pdfauthor={Shuyang Fan and Ze Wang}}
\newtheorem{theorem}{Theorem}[section]
\newtheorem{lemma}[theorem]{Lemma}

\newtheorem{proposition}[theorem]{Proposition}
\theoremstyle{definition}\newtheorem{example}[theorem]{Example}

\newcommand{\rk}{\operatorname{rank}}
\newcommand{\R}{\mathsf R}
\newcommand{\U}{\mathcal U}
\newcommand{\M}{\mathsf M}
\newcommand{\Sh}{\mathsf S}

\newcommand{\one}{\mathbf{1}}
\title{Exact Rank of the One-Layer Boundary\\of Matrix Multiplication}
\author{Shuyang Fan\\Surd AI\\\href{mailto:shuyang@surdai.com}{\texttt{shuyang@surdai.com}}\and Ze Wang\\Surd AI\\\href{mailto:wangze@surdai.com}{\texttt{wangze@surdai.com}}}
\date{November 29, 2026}
\begin{document}
\maketitle
\begin{abstract}
Consider the part of a $3\times3$ matrix product left after subtracting
the embedded product of its leading $2\times2$ blocks. Its 19 coordinate
monomials can be evaluated in 17 products of linear forms. This is the
minimum for a bilinear algorithm over every field. Deleting the single
contribution $A_{33}B_{33}$ to the
bottom-right output raises the optimum to 18. Adjoining one index to
each of the three index sets of an
$a\times b$ by $b\times c$ product gives a boundary of exact tensor rank
$ab+bc+ca+\max(a+b,b+c,c+a)+1$. Deleting the corner increases the rank
by one precisely when $\min(a,b,c)\ge2$. More generally, if the three
edge pairings have matrix weights, deleting the corner changes the rank
by $-1$, $0$, or $+1$ according as the least of their ranks is zero, one,
or at least two. An alternating sum along a path gives the ordinary
decomposition over the integers. Eliminating the old matrix blocks and
analyzing three slices of the remainder give matching lower bounds.
\end{abstract}

\section{Introduction}
Recursive matrix multiplication algorithms can handle an odd dimension
by peeling off a row or a column \cite{higham,peeling}. Take old blocks
$X$ of size $a\times b$ and $Y$ of size $b\times c$, and enlarge all three
index sets by one. The four remaining updates are
\[
 \begin{pmatrix}X&x\\u&\alpha\end{pmatrix}
 \begin{pmatrix}Y&y\\z&\beta\end{pmatrix}
 -\begin{pmatrix}XY&0\\0&0\end{pmatrix}
 =\begin{pmatrix}xz&Xy+x\beta\\uY+\alpha z&uy+\alpha\beta\end{pmatrix}.
\]
We evaluate this residual map separately from $XY$. Denote it by
$\Sh_\lambda$ when the last output is $uy+\lambda\alpha\beta$ and the
other three updates are as displayed. Its tensor rank $\R_F(\Sh_\lambda)$
over a field $F$ is the minimum number of products of a linear form in
the first input with a linear form in the second that compute all four
updates together.

\begin{theorem}[The ordinary boundary]\label{t:ordinary}
Let $a,b,c\ge1$ and $d=1+\max(a+b,b+c,c+a)$. For every field $F$,
\[
 \R_F(\Sh_\lambda)=ab+bc+ca+d+
 \one_{\{\lambda=0,\ \min(a,b,c)\ge2\}} .
\]
For $\lambda=1$ there is a decomposition over the integers with the
displayed number of terms.
\end{theorem}

For the $2\times2$ core, eliminating the three old blocks costs twelve
products. Five more suffice with the corner. After deletion, a five-term
completion would have to fit three disjoint supports of size at least two
into five positions. This explains the jump from $12+5$ to $12+6$.
Appendix~\ref{a:example} gives the explicit construction.

\paragraph{Relation to earlier work.}
Sch\"onhage studied reductions from total matrix multiplication to powers
of partial products \cite{schonhage}. Vrana allows the summands of the
individual output inner products to be selected and weighted
\cite{vrana}. The support of the ordinary boundary fits that setting:
the coefficient of $A_{ij}B_{jk}C_{ki}$ is the indicator that at least
one of $i,j,k$ is new. Our question concerns the finite, exact rank for
this particular support. Matrix-valued edge weights below also couple
different old indices. The elimination in Section~\ref{s:elim} uses
the substitution method for tensor rank \cite{landsberg}. Derksen
studies the relation between rank and completion \cite{derksen}.
The rank gap
under specialization is related to the classical distinction between
rank and border rank \cite{bini}. The one-index core is already connected
to the classical two-by-two product \cite{strassen,winograd}. Our
contribution here is the explicit classification, including the corner
and singular cases, together with matching decompositions and lower
bounds. We use no assumption about the exponent of matrix multiplication.

\section{Coordinates on the boundary}\label{s:coords}
We write the matrix multiplication tensor in the trilinear convention
\[
 \M_{a,b,c}=\sum_{i=1}^a\sum_{j=1}^b\sum_{k=1}^c A_{ij}B_{jk}C_{ki}.
\]
The $C$ variables test the entries of the output. In a simple tensor
$L(A)M(B)N(C)$, the first two forms are multiplied and $N$ specifies
the output update. Write $*$ for the new index on each wire. The corner
in this notation is $A_{**}B_{**}C_{**}$.
Let $\alpha,\beta,\gamma$ denote $A_{**},B_{**},C_{**}$.
The following table gives the six edge spaces. A symbol such as $A_+$
denotes the span of all its displayed coordinate vectors.
\begin{center}
\begin{tabular}{lcccc}\toprule
Factor & Old block & Plus coordinates & Minus coordinates & Corner\\ \midrule
$A$ & $A_{ij}$ & $A_+^i=A_{i*}$ & $A_-^j=A_{*j}$ & $\alpha$\\
$B$ & $B_{jk}$ & $B_+^j=B_{j*}$ & $B_-^k=B_{*k}$ & $\beta$\\
$C$ & $C_{ki}$ & $C_+^k=C_{k*}$ & $C_-^i=C_{*i}$ & $\gamma$\\ \bottomrule
\end{tabular}
\end{center}
Write $A_s=A_+\oplus A_-\oplus F\alpha$, with $B_s,C_s$ defined
cyclically. Exactly one new index gives the three faces
\begin{equation}\label{e:faces}
 H=\sum_{ij} A_{ij} B_+^j C_-^i
 +\sum_{jk} A_-^j B_{jk} C_+^k
 +\sum_{ki} A_+^i B_-^k C_{ki}.
\end{equation}
Exactly two new indices, together with the corner, give the small tensor
\begin{equation}\label{e:k}
 K_\lambda=\sum_i A_+^i\beta C_-^i
 +\sum_j A_-^j B_+^j\gamma
 +\sum_k \alpha B_-^k C_+^k+\lambda\alpha\beta\gamma .
\end{equation}
Thus $\Sh_\lambda=H+K_\lambda$. Products in these displays place one
factor in each of three distinct spaces. We always retain the factor
order $A,B,C$.

\section{Eliminating the three old blocks}\label{s:elim}
The terms in \eqref{e:faces} permit small linear forms to be absorbed
into their old variables. All the freedom obtained this way is the
following linear subspace of $A_s\otimes B_s\otimes C_s$:
\begin{equation}\label{e:free}
 \U=(A_s\otimes B_+\otimes C_-)
 +(A_-\otimes B_s\otimes C_+)
 +(A_+\otimes B_-\otimes C_s).
\end{equation}
The word completion will mean $K+U$ for $U\in\U$.

\begin{lemma}[Exact cost of the old blocks]\label{l:elim}
For every $K\in A_s\otimes B_s\otimes C_s$,
\[
 \R_F(H+K)=ab+bc+ca+\min_{U\in\U}\R_F(K+U).
\]
\end{lemma}
\begin{proof}
Take a decomposition with $t$ terms. The $A$ factors of the terms,
projected to the old $A$ block, span its $ab$ dimensions. Otherwise a
nonzero linear functional supported there annihilates every term.
Contracting the displayed tensor by this functional produces a nonzero
linear combination of distinct matrix units $B_+^j C_-^i$, a
contradiction. Choose $ab$ terms whose old projections form a basis.
The span of their full $A$ factors is the graph of a linear map from
the old block to $A_s$. Quotient by this graph, identifying the quotient
with $A_s$ by its restriction to $A_s$. The chosen terms are killed and
every $A_{ij}$ is replaced by a small linear form. Each extra contribution
belongs to the first face in \eqref{e:free}.

The old $B$ and $C$ slices are unchanged by this operation: in every
term containing such a variable the $A$ factor was already small.
Applying the same argument on $B$ and then $C$ kills at least $bc+ca$
further terms. The surviving tensor is a completion. This proves the
lower bound even if further terms vanished along the way.

Conversely, express $U$ as a sum of three faces. In the first face
write the coefficient of $B_+^j C_-^i$ as $L_{ij}\in A_s$. Add the
$ab$ terms $(A_{ij}-L_{ij})B_+^j C_-^i$ to a decomposition of $K+U$.
Make the two cyclic additions using the chosen expression for the other
faces. The result is $H+K$ and the number added is exactly $ab+bc+ca$.
\end{proof}

\begin{lemma}[Protected columns]\label{l:minor}
If $\lambda\ne0$, every completion of $K_\lambda$ has rank at least
$1+\max(a+b,b+c,c+a)$. If $\lambda=0$ and $c\ge1$, every completion
has $A$-flattening rank $a+b+1$, with cyclic counterparts.
\end{lemma}
\begin{proof}
Flatten along $A$. In columns $\beta C_-^i$, $B_+^j\gamma$,
$\beta\gamma$ the rows $A_+^i,A_-^j,\alpha$ give
$\operatorname{diag}(I_a,I_b,\lambda)$. None of the free faces affects
these columns. When $\lambda=0$, a row relation must therefore be
supported on $\alpha$. The $\alpha$ slice contains an unaffected identity
block on $B_-\otimes C_+$ of size $c$, ruling out this last relation.
Cyclic relabeling gives all three flattenings.
\end{proof}

\section{An integral decomposition from an alternating path}\label{s:path}
We construct the minimizing completion for a nonzero corner. First take
$a=b=c=m$ and index the coordinates on each wire by $i=0,\ldots,m-1$.
Use nodes $\ell=0,\ldots,2m$ of a path, equipped with scalar weights
$w_\ell=(-1)^\ell$. Define two families of functions on its nodes by
\[
 P_i(\ell)=\one_{\{\ell\in\{2i,2i+1\}\}},\qquad
 Q_i(\ell)=-\one_{\{\ell>2i\}} .
\]
Write $[f]=\sum_\ell w_\ell f(\ell)$.

\begin{lemma}[Path moments]\label{l:moments}
One has $[1]=1$ and $[P_iQ_j]=\delta_{ij}$. Every nonempty product of
only $P$ functions has moment zero. The same assertion holds for products
of only $Q$ functions.
\end{lemma}
\begin{proof}
A pure $P$ product is constant on the pairs $(0,1),(2,3),\ldots$ and
vanishes at $2m$. A pure $Q$ product vanishes at $0$ and is constant on
$(1,2),(3,4),\ldots$. The two weights on each pair add to zero. On the
support of $P_i$, the tail defining $Q_j$ contains both nodes if $j<i$,
neither if $j>i$, and only the odd node if $j=i$. Its value and that
node's weight are both $-1$.
\end{proof}

Put
\[
 U_A(\ell)=\alpha+\sum_i P_i(\ell)A_+^i+\sum_j Q_j(\ell)A_-^j,
\]
and define $U_B,U_C$ cyclically. The tensor
\begin{equation}\label{e:path}
 S=\sum_{\ell=0}^{2m} w_\ell U_A(\ell)U_B(\ell)U_C(\ell)
\end{equation}
is a sum of $2m+1$ simple tensors. To identify it modulo $\U$, sort the
monomials in its expansion by the number of central variables.
The all-central term has coefficient one. With two centers, a single
$P$ or $Q$ has zero moment. With one center, equal signs give zero
and opposite signs give a Kronecker delta. Three of these pairings
are exactly the three required terms in \eqref{e:k}. The reversed
pairings lie in \eqref{e:free}. With no center, three equal signs
give zero. Every mixed cyclic string of three signs has a unique
transition from $+$ to $-$, belonging respectively to $B_+C_-$,
$C_+A_-$, or $A_+B_-$. The corresponding term is free. Thus
$S-K_1\in\U$.

This gives the actual old-variable corrections. For example, the terms
of $S-K_1$ assigned to $B_+^j C_-^i$ have coefficient
\begin{equation}\label{e:corr}
 L^A_{ij}=[P_j Q_i U_A].
\end{equation}
Subtract $L^A_{ij}$ from $A_{ij}$ in \eqref{e:faces} and do the same on
the other faces. Equations \eqref{e:path} and \eqref{e:corr} now give
a decomposition of the whole boundary. Every coefficient is integral.
The paired cancellations in Lemma~\ref{l:moments} remain valid in
characteristic two.

For arbitrary dimensions let $m$ be their median and $L$ their maximum.
Truncate each wire at $m$, deleting excess edge variables from the path
construction and restricting the Kronecker identities accordingly.
At most one wire has elements beyond this truncation. For each such
element add the missing pure two-star monomial from \eqref{e:k}.
The completion uses $2m+1+L-m=L+m+1$ terms. Restore all old variables
with Lemma~\ref{l:elim}, including those involving indices beyond $m$.
Their path corrections are zero. Lemma~\ref{l:minor} attains the same
count from below.

Finally if $\lambda\ne0$, multiply $\alpha$ and the old $B$ block by
$\lambda$, and $C_+$ by $\lambda^{-1}$. This invertible change leaves
all face and double-star coefficients unchanged and sends the unit
corner to $\lambda$. This proves the nonzero-corner part of
Theorem~\ref{t:ordinary}.

\section{Deleting the corner}\label{s:hollow}
Taking the unit-corner decomposition and subtracting $\alpha\beta\gamma$
costs at most one extra term. Why can an algorithm for the hollow boundary
sometimes require that extra term? The square case isolates the obstruction.

\paragraph{The square case.} Suppose $a=b=c=n$ and a completion of $K_0$
has $2n+1$ terms. Lemma~\ref{l:minor} shows that its factors on each of
the three legs are a basis. Record the terms in which each central
coordinate occurs. All three pairwise double contractions by central
coordinate functionals vanish. Independence on the remaining leg shows
that the three recorded sets are pairwise disjoint. Each set has at
least $n$ elements because its central slice has a protected $n\times n$
identity block. For $n\ge2$ the required $3n$ positions do not fit into
$2n+1$. For $n=1$ the three two-star monomials themselves give the
three-term completion, as the lower bound predicts.

For a rectangle, only one leg is guaranteed to form a basis when the
largest flattening bound is met. The next argument supplies the missing
independence information.

\begin{proposition}\label{p:hollow}
After a cyclic permutation put $c=\min(a,b,c)$. The least rank of a
completion of $K_0$ is $a+b+1$ if $c=1$ and $a+b+2$ if $c\ge2$.
\end{proposition}
\begin{proof}
Let $d=a+b+1$. Lemma~\ref{l:minor} gives the lower bound $d$. For $c=1$
the $a+b+c$ terms of $K_0$ realize it. Assume henceforth $c\ge2$ and
write a putative $d$-term completion as $\sum_{t=1}^d x_t y_t z_t$.
The $x_t$ form a basis of $A_s$. Denote the coefficients of the central
coordinates in $x_t,y_t,z_t$ by $u_t,v_t,w_t$, respectively. Let
$I=\{t:v_t\ne0\}$ and $J=\{t:w_t\ne0\}$. There are no terms with two
centers in the completion. Therefore
\begin{equation}\label{e:double}
 \sum_t v_tw_t x_t=0,\quad
 \sum_t u_tv_t z_t=0,\quad
 \sum_t u_tw_t y_t=0 .
\end{equation}
The first equation gives $I\cap J=\varnothing$.

The $\beta$ slice is the direct sum of the mandatory rank-$a$ block
on $A_+\otimes C_-$ and an arbitrary block on $A_-\otimes C_+$.
Indeed, the only free face containing $\beta$ is $A_- B_s C_+$.
The $\gamma$ slice has the analogous rank-$b$ block on $A_-\otimes B_+$
and an arbitrary block on $A_+\otimes B_-$. Hence $|I|\ge a$ and
$|J|\ge b$. The $\alpha$ slice contains a protected identity of size
$c$ on $B_-\otimes C_+$.

If $|I|=a$ and $|J|=b$, rank $a$ of the $\beta$ slice forces the
$z_t$ for $t\in I$ to be independent. Rank $b$ of the $\gamma$ slice
similarly forces independence of the $y_t$ for $t\in J$. The last
two equations of \eqref{e:double} kill $u_t$ on $I\cup J$. Only one
position remains for the $\alpha$ slice, contradicting $c\ge2$.

If $|I|=a+1$ and $|J|=b$, the same reasoning on $J$ kills $u_t$
there. Since $I\cup J$ is all positions and the $\alpha$ slice is
nonzero, some $u_t$ on $I$ is nonzero. The middle equation of
\eqref{e:double} gives a nontrivial dependence among the $z_t$ on $I$.
Their span has dimension at most $a$ and contains the $C$-side image of
the $\beta$ slice, whose dimension is at least $a$. Equality holds.
The disjoint block description forces the free block to be zero, so
this image, and the whole span of these $z_t$, is $C_-$. The $\alpha$
slice uses only positions in $I$. Its $C$ factors then belong to $C_-$,
contradicting the required $B_-C_+$ block.

The last possibility is $|I|=a$, $|J|=b+1$. Independence of the $z_t$
on $I$ forces $u_t=0$ there. The last equation of \eqref{e:double}
gives a nontrivial dependence of the $y_t$ on $J$. Their span has
dimension $b$ and equals the $B$-side image $B_+$ of the $\gamma$
slice. The $\alpha$ slice would then use only $B_+$, again impossible.
These cases exhaust the $d$ positions. The unit-corner construction
with one extra term attains $d+1$.
\end{proof}

Combining Proposition~\ref{p:hollow} with Lemma~\ref{l:elim} completes
the proof of Theorem~\ref{t:ordinary}.

\section{A classification with three matrix weights}\label{s:weighted}
Keep $H$ from \eqref{e:faces}. For square matrices $D_a,D_b,D_c$ of
orders $a,b,c$ over $F$, respectively, replace $K_\lambda$ by
\begin{align}
 K_{D,\lambda}={}&\beta\sum_{i,i'} (D_a)_{ii'} A_+^i C_-^{i'}
   +\gamma\sum_{j,j'} (D_b)_{jj'} B_+^j A_-^{j'}\notag\\
   &+\alpha\sum_{k,k'} (D_c)_{kk'} C_+^k B_-^{k'}
   +\lambda\alpha\beta\gamma .\label{e:weighted}
\end{align}
These matrices need not be symmetric. Off-diagonal entries couple
different old wire indices, which is why specifying precisely which
three single-star faces stay intact is important.

\begin{theorem}[Matrix weights]\label{t:weighted}
Let $p=\rk D_a$, $q=\rk D_b$, $r=\rk D_c$, $s=\min(p,q,r)$ and
$m=\max(p+q,q+r,r+p)$. Over every field,
\[
 \R_F(H+K_{D,\lambda})=ab+bc+ca+m+
 \begin{cases}
     1,&\lambda\ne0,\\
     \min(2,s),&\lambda=0.
 \end{cases}
\]
\end{theorem}
\begin{proof}
Use Lemma~\ref{l:elim}. Factor $D_a$ into $p$ outer products with the
$p$ left factors independent and the $p$ right factors independent
(a full rank factorization). Its contribution pairs $p$ independent
linear forms in $A_+$ with $p$ independent forms in $C_-$. The
factorizations of $D_b,D_c$ similarly use $(B_+,A_-)$ and
$(C_+,B_-)$. Each of the six spaces appears once, so all six changes
of basis can be made simultaneously. Call the spans of the chosen
linear forms the active spaces and retain each of the three centers.

Project each edge space onto its active space, fixing that space
pointwise. The projected free faces lie in the three free faces of the
active problem. The mandatory tensor becomes the sum of three identity
pairings of sizes $p,q,r$, together with its corner. Projection gives
a lower bound by the minimum completion rank of this active problem.
Conversely every active completion embeds into the original small
spaces and each of its free terms remains admissible there. The minimum
costs agree. The old-block charge continues to use the original dimensions
$a,b,c$.

If $s\ge1$, the nonzero-corner part follows from Section~\ref{s:path}
on the active spaces and the zero-corner part from
Proposition~\ref{p:hollow}. If $s=0$, permute cyclically to put
$r=0$. The $A$ flattening has the protected blocks $I_p,I_q$ and,
when present, the singleton $\lambda$. Their total rank is
$p+q+\one_{\{\lambda\ne0\}}$. Taking the free part to be zero realizes
exactly that cost by the two remaining pairings and the possible corner.
The same argument includes $p=q=0$.
\end{proof}

\begin{example}[Degenerate edge weights]\label{ex:degenerate}
Take $(a,b,c)=(2,2,1)$ over $\mathbb F_5$ and
\[
 D_a=\begin{pmatrix}1&2\\2&4\end{pmatrix},\quad
 D_b=\begin{pmatrix}0&1\\1&0\end{pmatrix},\quad D_c=(3).
\]
The old blocks cost $8$. The ranks $(1,2,1)$ give $m=3$ and $s=1$.
The total rank is $12$ both with and without the corner. Replacing
$D_c$ by zero leaves the old blocks intact and makes the ranks $11$
and $12$ for corners $0$ and $1$, respectively. The companion program
exports all twelve terms for $D_c=(3)$ and corner zero.
\end{example}

\paragraph{Varying one edge pairing.}
Theorem~\ref{t:weighted} predicts all three possible directions of
change at the same ambient size. Table~\ref{tab:corner-control} fixes
$a=b=c=2$, the field $\mathbb F_5$, and $D_a=D_b=I_2$. Within each
row the only change to the target tensor is the deletion of the corner.
The verifier constructs the six decompositions and compares each of their
$9^3=729$ coefficients with the defining tensor. All 4,374 coefficients
agree. The theorem supplies the lower bounds, so the constructed lengths
in the table are optimal.

\begin{table}[htbp]
\centering
\caption{Cost of deleting one corner at fixed size over $\mathbb F_5$.
The change is the cost at $\lambda=0$ minus the cost at $\lambda=1$.}
\label{tab:corner-control}
\begin{tabular}{lrrr}\toprule
Third weight $D_c$ & With corner & Without corner & Change\\\midrule
$\operatorname{diag}(0,0)$ & 17 & 16 & $-1$\\
$\operatorname{diag}(1,0)$ & 17 & 17 & $0$\\
$\operatorname{diag}(1,1)$ & 17 & 18 & $+1$\\\bottomrule
\end{tabular}
\end{table}

\section{Consequences and scope}\label{s:consequences}
\paragraph{Extending a given algorithm.}
Subadditivity and Theorem~\ref{t:ordinary} give
\[
 \R_F(\M_{n+1,n+1,n+1})\le\R_F(\M_{n,n,n})+3n^2+2n+1 .
\]
The $n$ saved products are measured relative to expanding the boundary
into its $3n^2+3n+1$ coordinate monomials. An optimal decomposition of
the full tensor can interact with the core. Consequently the equality
for the boundary does not supply an equality for the difference of the
two full ranks. Repeated unit extensions alone have a cubic leading term.

For a concrete scale, the rational catalogue of Tilloy \cite{tilloy}
gives a 432-by-432 product in $19{,}665{,}128$ products. Its core recipe
uses $432=18\cdot 24$ and $3{,}031\cdot 6{,}488=19{,}665{,}128$.
Appending the exact boundary costs $3(432)^2+2(432)+1=560{,}737$.
This gives a full 433-by-433 algorithm over $\mathbb Q$ with
$20{,}225{,}865$ products. The entry for side 433 in the same pinned
catalogue uses $20{,}226{,}296$. The difference of 431 is a comparison
to those specific published recipes. The lower bound proved here
concerns the $560{,}737$-term correction.

\paragraph{Specialization.} Fix $a,b,c\ge2$ and write
$h=ab+bc+ca+1+\max(a+b,b+c,c+a)$. The polynomial curve
$K_0+H+t\alpha\beta\gamma$ has generic rank $h$ over $F(t)$ and rank
$h+1$ at the origin. The nonzero-corner construction is rational in
$t$, since it uses only the scalings $t,t^{-1}$. Hence the geometric
border rank of $\Sh_0$ over an algebraic closure is at most $h$.
This proves a strict separation of exact rank and geometric border
rank for this family. It leaves the exact border rank open.

There is also a finite-field-sensitive version for powers. If $F$
contains at least $k+1$ distinct nonzero elements, interpolate the
degree-at-most-$k$ tensor-valued polynomial $\Sh_t^{\otimes k}$ from
its values at those elements to recover $\Sh_0^{\otimes k}$. Distributing
the scalar interpolation weights across simple tensors gives
$\R_F(\Sh_0^{\otimes k})\le(k+1)h^k$. This hypothesis specifies the
field used for the interpolation, whereas the exact ranks in
Theorems~\ref{t:ordinary} and~\ref{t:weighted} hold over every field.

\paragraph{A sparse family.}
Equation~\eqref{e:corr} also identifies ordinary face monomials that can
be deleted at exactly unit cost. Number the indices on each wire from
zero and let $m$ be the median of $a,b,c$. On each of the three faces
retain an arbitrary set of cells $E_A,E_B,E_C$ containing every in-range
cell $0\le i\le j<m$ in its cyclic indexing. For the ordinary full-rank
edge pairings,
\[
 \R_F(\Sh_{\lambda,E})=
 |E_A|+|E_B|+|E_C|+1+\max(a+b,b+c,c+a)
 +\one_{\{\lambda=0,\min(a,b,c)\ge2\}} .
\]
Indeed $P_jQ_i=0$ on the path when $i>j$, and the correction also
vanishes if either index is outside the active median. Thus every
permitted deletion removes a standalone simple tensor in the constructed
upper bound. This remains true after the diagonal scaling for nonzero
$\lambda$ (the coordinate monomial itself has total scaling one).
For a hollow boundary of minimum dimension one, use the uncorrected
face monomials and the three two-star sums. The reverse bound follows
by adding back the missing cells, one simple tensor per cell, and
applying Theorem~\ref{t:ordinary}. An arbitrary mask on the faces need
not permit these deletions. Characterizing masks outside this sufficient
condition is a separate question.

\section{Verification of the constructions}\label{s:verify}
The verification code and certificates are available in the
\href{https://github.com/Surd-AI/matrix-multiplication-boundary-rank}{companion repository}.
The source snapshot used for this version is
\href{https://github.com/Surd-AI/matrix-multiplication-boundary-rank/tree/acf91920fb40f89cdc4b73ea0c718d37f53e94fd}{revision \texttt{acf91920fb40}}.
From the repository root,
run \texttt{python scripts/verify.py} with Python 3.9 or later to
reproduce Table~\ref{tab:corner-control} and the checks below. The verifier
uses the standard library. Its output coordinate $(i,k)$ corresponds
to $C_{ki}$ in the trilinear convention.

\paragraph{Integer path construction.}
For 136 rectangular or square boundaries and ten hollow squares, the
verifier compares the expanded sparse decomposition with the tensor
defined directly by its index triples. Equality of the two dictionaries
also checks the zero coefficients. Deleting the first summand makes the
comparison fail in all 136 full-boundary cases. A separate implementation
of individual term lookup gives the same factors as the sequential generator.

\paragraph{Matrix weights.}
With a fixed seed the verifier generates matrices of prescribed rank,
mixing their rows and columns independently. It checks 642 tensors in
each of $\mathbb F_2,\mathbb F_3,\mathbb F_5,\mathbb F_{101}$.
All 2,568 expansions match their targets, with 75,604 simple summands
in total. Table~\ref{tab:corner-control} is a separate six-case control
in which the third edge pairing and the corner can be inspected directly.
The repository includes the full twelve-term decomposition of
Example~\ref{ex:degenerate} at corner zero.

\paragraph{End-to-end test at side 433.}
We evaluated the full algorithm of Section~\ref{s:consequences} on one
fixed pseudorandom input pair modulo 1009 and a second pair modulo 10007.
Each evaluation used all $20{,}225{,}865$ bilinear products. All $433^2
=187{,}489$ output entries in each run agreed with conventional modular
matrix multiplication. These two tests exercise the implementation,
including the interface between the 432-dimensional core and the shell.
The upper bound over $\mathbb Q$ follows from composing the rational
core with the integral boundary identity. To replay the tests, install
NumPy and threadpoolctl and run \texttt{python scripts/verify433.py --fetch}.
The script verifies the upstream coefficient files by SHA-256.

\section*{Acknowledgments and use of AI}
This work was carried out under the Surd AI project. GPT-6.2 Astra was
used in developing the constructions and proofs, implementing and checking
the decompositions, searching related literature, and drafting and editing
the manuscript.

\appendix
\section{A complete small example}\label{a:example}
Consider the first square where the two ranks differ, $a=b=c=2$.
Here is a seventeen-term recipe without any rank search. On leg $A$,
write $p_i=A_+^i$ and $q_j=A_-^j$ for $i,j\in\{0,1\}$. Use the five
forms in the table below and use the cyclic copies of the same table
on the other two legs.
\begin{center}
\begin{tabular}{crl}\toprule
Node & Sign & $U_A$\\\midrule
0 & $+1$ & $\alpha+p_0$\\
1 & $-1$ & $\alpha+p_0-q_0$\\
2 & $+1$ & $\alpha+p_1-q_0$\\
3 & $-1$ & $\alpha+p_1-q_0-q_1$\\
4 & $+1$ & $\alpha-q_0-q_1$\\\bottomrule
\end{tabular}
\end{center}
Start with the five products in \eqref{e:path}. The correction matrix
of linear forms to subtract on the $A$ face is
\[
 (L^A_{ij})_{i,j=0,1}=
  \begin{pmatrix}U_A(1)&-q_1\\0&U_A(3)\end{pmatrix}.
\]
For instance its upper-right entry is $U_A(3)-U_A(2)=-q_1$.
Add the four terms $(A_{ij}-L^A_{ij})B_+^j C_-^i$ and their two cyclic
copies. This gives five plus twelve products. As an individual
coefficient check, $\alpha B_+^0 C_-^0$ has coefficient
$[P_0Q_0]=1$ in the path sum and coefficient $-1$ in the first face
correction. It vanishes in the target, whereas $A_+^0\beta C_-^0$
survives with coefficient one. The corner coefficient is
$1-1+1-1+1=1$.

The lower bound can be read directly at this size. Quotienting out
three old blocks costs $4+4+4$ terms. The protected five columns on a
leg force another five. After deleting the corner, equality at five
would give three disjoint central supports, each of size at least two,
in a set of size five. An additional term subtracting the corner from
the displayed construction is thus optimal.

\section{Comparing the boundary with familiar tensors}\label{a:slices}
The full boundary of the smallest cube is the two-by-two product with
one coordinate monomial removed. To see the classical connection,
consider the term $(A_{21}+A_{22})B_{11}(C_{12}-C_{22})$ in Strassen's
algorithm, with one-based indices and the trace convention. Its three
coefficient matrices have rank one and the trace of their product is
one. Write those matrices as $u_1v_2^T,u_2v_3^T,u_3v_1^T$. Then the
product of the pairings $v_i^T u_i$ is one. Rescale the constituent
vectors, keeping the three matrices fixed, to make all pairings one.
On wire $i$, extend $u_i$ by a basis of $\ker(v_i^T)$. The resulting
three changes of basis preserve the matrix multiplication tensor and
take the chosen term to a specified coordinate corner. Subtracting it
leaves six terms. Adding a corner to a decomposition of the difference
would give the full two-by-two product, whose rank is seven
\cite{strassen,winograd}. This explains the classical origin of the
$a=b=c=1$ case of Theorem~\ref{t:ordinary}.

For larger squares one can distinguish the shell from full multiplication
using only slices.
\begin{proposition}
For $a=b=c=n\ge1$ and every corner weight $\lambda$, the largest
ordinary matrix rank of a one-leg slice of $\Sh_\lambda$ is $3n+1$,
on each of its three legs.
\end{proposition}
\begin{proof}
Fix the first input $A=\left(\begin{smallmatrix}X&x\\u&\alpha\end{smallmatrix}\right)$.
At $B=\left(\begin{smallmatrix}Y&y\\z&t\end{smallmatrix}\right)$ the output of its slice is
\[
 \begin{pmatrix}xz&Xy+xt\\ uY+\alpha z&uy+\lambda\alpha t\end{pmatrix}.
\]
The input blocks $Y,z,(y,t)$ contribute at most $n,n,n+1$ dimensions
to the image, respectively. Choose $X=I$, $x=e_1$, $u=e_1^T$ and
$\alpha=0$. The $Y$ block fills the last row restricted to the first
$n$ columns. The $z$ block occupies an independent $n$-dimensional
space in the top left. The last column is the image of $(y,t)$ under
$\left(\begin{smallmatrix}I&e_1\\e_1^T&0\end{smallmatrix}\right)$,
which is invertible even in characteristic two. The three contributions
are independent. Cyclic symmetry gives the other legs.
\end{proof}
For $n\ge2$, $3n+1<(n+1)^2$. Therefore the square shell has no
invertible slice, whereas multiplication in a unital algebra of the
same dimension has one at its unit. This excludes a direct identification
with such a multiplication tensor. The argument only concerns isomorphism
in the given format.

\section{Recovering the coefficients for matrix weights}
The proof of Theorem~\ref{t:weighted} uses a projection to establish the
lower bound. To implement the upper bound, it is useful to describe how
to lift a decomposition on the active dimensions without paying for a
second set of old blocks. The following procedure works over a field with
exact arithmetic.

\paragraph{Factor the three pairings.}
For a nonzero residual weight matrix $D$ choose a nonzero entry
$D_{ij}$. Record the outer product
$D_{:j}(D_{i:}/D_{ij})$ and subtract it. The residual has a zero $i$th
row and a zero $j$th column. After permuting the pivot to the leading
position, the remaining block is the Schur complement of that pivot,
so the rank has dropped by one. Repeating yields exactly $\rk D$ pairs.
The recorded left forms are independent, as successive residuals
vanish on each earlier pivot row and the new pivot is nonzero. The
right forms are independent by the corresponding column argument.
Apply this procedure on each wire and express its active coordinates
as the resulting pairs of linear forms in physical edge variables.

\paragraph{Lift a face correction.}
When the proof takes the free part to be zero, directly emit the
rank-one factors of each pairing and the corner if present. For the
other branches, use the path with the specified scaling and, in the
hollow case, its single corner subtraction.
Use the construction on the active dimensions to write its small
sum as the mandatory active tensor plus its three free faces. Suppose
one term of the first free face is $L\,v\,w$, with
$L\in A_s$, $v=\sum_j v_j B_+^j$ and $w=\sum_i w_i C_-^i$ expressed
in the full physical coordinates. For each physical cell $(i,j)$,
add $v_jw_i L$ to a correction accumulator $L^A_{ij}$. The lifted
path sum then contributes $\sum_{ij}L^A_{ij}B_+^j C_-^i$ on that
face. Restore the old block by emitting exactly one product per cell,
$(A_{ij}-L^A_{ij})B_+^j C_-^i$. Repeat this accumulation on the two
cyclic faces. At cells outside the support of all lifted forms, the
accumulator is zero and the emitted term is the original face monomial.
The single product per physical cell is what keeps the charge at
$ab+bc+ca$, including for singular weights.

\paragraph{Audit the expansion.}
For dimensions $(a,b,c)$ a physical left position $(i,j)$ has index
$i(b+1)+j$, a right position $(j,k)$ has index $j(c+1)+k$ and an output
position $(i,k)$ has index $i(c+1)+k$, all zero-based. Expand each
sparse term by multiplying one coefficient from each of its three
maps and summing under that triple of indices. On a one-star face
the target coefficient is one, on an edge pairing it is the specified
matrix entry, and at the corner it is $\lambda$. All other coordinates
have coefficient zero. This check includes off-diagonal couplings of
the weights and would detect, for example, a transposition of a
nonsymmetric edge weight.

% Keep the bibliography together instead of leaving three entries alone.
\end{document}